\documentclass[letterpaper]{article} 
\usepackage{aaai2027}  
\usepackage[hyphens]{url}  
\usepackage{graphicx} 
\usepackage{natbib}  
\usepackage{caption} 
\usepackage{algorithm}
\usepackage{algorithmic}
\usepackage{multirow}
\usepackage{makecell}

\usepackage[utf8]{inputenc} 
\usepackage{amsmath}        
\usepackage{amssymb}        
\DeclareUnicodeCharacter{2212}{-} 
\usepackage{arydshln}
\usepackage{booktabs}
\usepackage{pifont}
\usepackage{newfloat}
\usepackage{listings}
\DeclareCaptionStyle{ruled}{labelfont=normalfont,labelsep=colon,strut=off} 
\floatstyle{ruled}
\newfloat{listing}{tb}{lst}{}
\floatname{listing}{Listing}

\usepackage{booktabs}

\title{Continual Multilingual Automatic Speech Recognition Expansion \\via Identity-Guided Acoustic Modulation}
\author{
    Hong Han\textsuperscript{\rm 1}, Bo-Lin Zhang\textsuperscript{\rm 1}, Xin Luo\textsuperscript{\rm 1},  Bingheng Yan\textsuperscript{\rm 2}, Guanqun Xu\textsuperscript{\rm 2}, Jianxun Jiang\textsuperscript{\rm 2}, 
    \\Xin-Shun Xu\textsuperscript{\rm 1}\thanks{Corresponding Author}\\
}
\affiliations{
    \textsuperscript{\rm 1}School of Software, Shandong University, Jinan, China\\
    \textsuperscript{\rm 2}Jinan Inspur Data Technology Co., Ltd\\

    sparkinhan@163.com, \{blingzzzh, luoxin.lxin\}@gmail.com, \{yanbh, xuguanqunbj, jiangjianxun01\}@inspur.com, xuxinshun@sdu.edu.cn
}

\begin{document}

\maketitle

\begin{abstract}
Continual multilingual automatic speech recognition (MASR) expansion aims to extend pretrained MASR models to new languages while preserving previously acquired capabilities. Existing methods commonly freeze the encoder and adapt decoder components to reduce update costs and mitigate forgetting. However, we identify two underexplored challenges that become particularly critical under language-agnostic inference. First, decoder-side language identification (LID) may be biased toward acoustically similar seen languages. Second, acoustic shifts may make encoder outputs less aligned with the pretrained decoder. To address these challenges, we propose IGA, an identity-guided acoustic residual modulation framework for continual MASR expansion with a frozen encoder. IGA employs a decoder-independent Dual-Scale Attention (DSA) Router that captures complementary global and local temporal cues for accurate LID, together with Similarity-Defense Dynamic Weighting (SD-DW) to mitigate LID forgetting of confusable historical languages. It further introduces language-specific Acoustic Residual Modulation (ARM), conditioned on the router-derived identity feature, to reduce encoder-decoder mismatch before LoRA-based decoding. Extensive experiments on the CL-MASR benchmark with Whisper-small and Whisper-large-v2 demonstrate that IGA consistently outperforms existing state-of-the-art continual MASR methods while maintaining a favorable stability-plasticity balance.
\end{abstract}


\section{Introduction}
Automatic speech recognition (ASR) is an important technology for speech-driven human-computer interaction, information access, and educational accessibility \cite{sun2022minimising, reitmaier2022opportunities}. Multilingual ASR (MASR) further enables a single model to recognize speech across multiple languages, making it essential for cross-lingual communication and global access to information \cite{hou2020large, li2022massively}. Large pretrained audio models such as Whisper \cite{radford2023robust} have advanced MASR by learning shared acoustic and linguistic representations from large-scale multilingual data. Nevertheless, language coverage remains highly uneven. High-resource languages benefit from abundant transcribed speech and strong support from pretrained models, whereas most low-resource languages remain poorly recognized or unsupported \cite{jia2025low}. As data for new languages become available over time, efficiently expanding pretrained MASR systems without retraining from scratch becomes an important practical problem.

\begin{figure}[t]
\centering
\includegraphics[width=0.9\columnwidth]{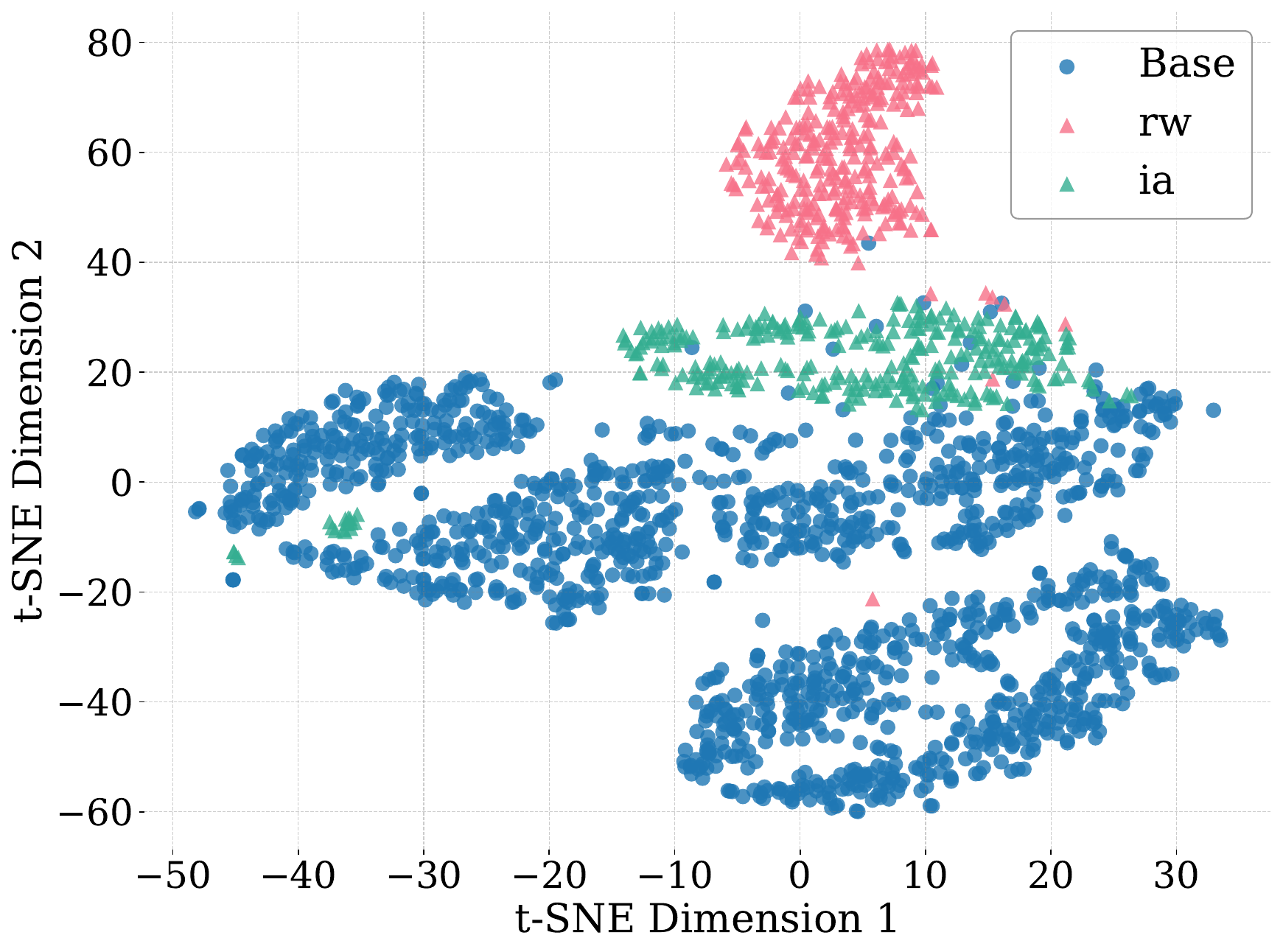}
\caption{\small t-SNE visualization of features extracted by the frozen Whisper encoder. Base denotes the supported languages before continual expansion.}
\label{fig_1}
\end{figure}

A straightforward solution is to fine-tune the pretrained model on data from each new language. In continual expansion, however, naive fine-tuning often degrades performance on previously learned languages, resulting in catastrophic forgetting \cite{goodfellow2015empirical, pineiro2024weighted}. Moreover, updating the encoder can alter the pretrained acoustic feature space, while encoder-side Low-Rank Adaptation (LoRA) \cite{hu2021lora} may overfit to limited new-language data \cite{kwok_TwoStage-LoRA-Strategy_2025}. Consequently, continual MASR methods, from earlier studies \cite{dellalibera_CLMASR-Continual-Learning_2024} to recent representative approaches such as A-GEM-M \cite{kwok_Continual-Learning-Optimizations_2024}, ER-E-B \cite{kwok_Continual-Learning-Embedding_2024}, and Two-Stage LoRA \cite{kwok_TwoStage-LoRA-Strategy_2025}, commonly freeze the encoder and focus on decoder adaptation.

In practice, multilingual ASR systems often operate under language-agnostic inference, where language identity is not provided at inference time and must be inferred directly from the input speech \cite{datta2020language, khassanov2024dual, vander2026efficient}. Under this setting, we identify two underexplored challenges in expanding frozen-encoder models to new languages through decoder-side adaptation, as qualitatively illustrated by the feature distributions in Fig. \ref{fig_1}. First, for languages such as Interlingua (ia), whose features largely overlap with the base-language region, decoder-side language identification (LID) may be biased toward acoustically similar seen languages, leading to incorrect adaptation paths and cross-language interference. Second, for languages such as Kinyarwanda (rw), whose features form a separate cluster from the base-language region, the resulting acoustic distribution shifts may make frozen-encoder outputs less aligned with the pretrained decoder, thereby limiting decoder-only adaptation. These observations motivate us to decouple LID from autoregressive decoding and introduce language-specific acoustic modulation before transcription.

To this end, we propose IGA, a novel identity-guided acoustic residual modulation framework for continual MASR expansion. To address the LID issue, IGA decouples LID from the autoregressive decoder using a Dual-Scale Attention (DSA) Router, which predicts language identity directly from frozen-encoder outputs. By combining global and local temporal attention, DSA captures complementary acoustic cues for more reliable language routing. Moreover, to mitigate LID forgetting for potentially confusable historical languages, the router is trained with the Similarity-Defense Dynamic Weighting (SD-DW) strategy, which emphasizes historical samples acoustically similar to the current language. To address the acoustic shift issue, IGA introduces Acoustic Residual Modulation (ARM), a language-specific module conditioned on the router-derived identity feature, thereby linking language routing with acoustic recalibration. Specifically, ARM performs gated residual modulation over frozen-encoder outputs before LoRA-based decoding, enabling language-specific acoustic recalibration at the encoder-decoder interface while keeping the encoder frozen.

The main contributions of this paper are summarized as follows:
\begin{itemize}
\item{We identify two key challenges in continual MASR expansion under language-agnostic inference: LID confusion for acoustically close new languages and encoder-decoder mismatch for acoustically shifted languages.}

\item{We design a decoder-independent DSA Router that combines global and local temporal cues from frozen-encoder outputs, and use SD-DW to mitigate LID forgetting by strengthening decision boundaries for potentially confusable historical languages.}

\item{We propose ARM, a language-specific modulation module conditioned on the router-derived identity feature to modulate frozen-encoder outputs before decoder LoRA adaptation.}

\item{Experiments on the CL-MASR benchmark \cite{dellalibera_CLMASR-Continual-Learning_2024} with Whisper-small and Whisper-large-v2 show that IGA achieves state-of-the-art performance among the compared continual MASR methods, while effectively balancing stability and plasticity.}
\end{itemize}

\section{Related Work}
\label{section2}

\subsection{Continual Multilingual ASR Expansion}
Large-scale multilingual ASR models \cite{radford2023robust, zhang2023google, lugosch2022pseudo} have substantially improved speech recognition across multiple languages by learning shared acoustic and linguistic representations from broad multilingual corpora. However, extending such models to newly introduced low-resource languages remains difficult because full retraining demands substantial computational resources and storage capacity. Continual learning \cite{de2021continual, wang2024comprehensive} provides a practical framework for sequential language expansion, where the model is updated for new languages while preserving performance on previously learned languages.

Classic continual learning methods, including replay-based \cite{rolnick2019experience, chaudhryefficient, buzzega2020dark}, regularization-based \cite{kirkpatrick2017overcoming, li2017learning, aljundi2018memory, zhao2025attraction}, and architecture-based approaches \cite{rusu2016progressive, mallya2018piggyback, wang2022learning}, have been evaluated for continual MASR expansion on the CL-MASR benchmark \cite{dellalibera_CLMASR-Continual-Learning_2024, NEURIPS2025_376b1b13}, but show limited effectiveness. Recent MASR-specific methods improve performance through tailored designs. A-GEM-M \cite{kwok_Continual-Learning-Optimizations_2024} constrains decoder updates and suppresses abnormal outputs from unused language embeddings. ER-E-B \cite{kwok_Continual-Learning-Embedding_2024} preserves language-specific token embeddings and improves decoding with task-aware candidate selection. Two-Stage LoRA \cite{kwok_TwoStage-LoRA-Strategy_2025} separates LID from transcription adaptation with plug-and-play LoRA modules. However, these methods still rely exclusively on the decoder for both LID and ASR adaptation. This decoder-centric design may bias LID predictions toward acoustically similar seen languages and constrain ASR adaptation under acoustic distribution shifts. IGA preserves the frozen-encoder paradigm while addressing these limitations through a decoder-independent router and identity-guided encoder output modulation.

\begin{figure*}[t]
\centering
\includegraphics[width=0.97\textwidth]{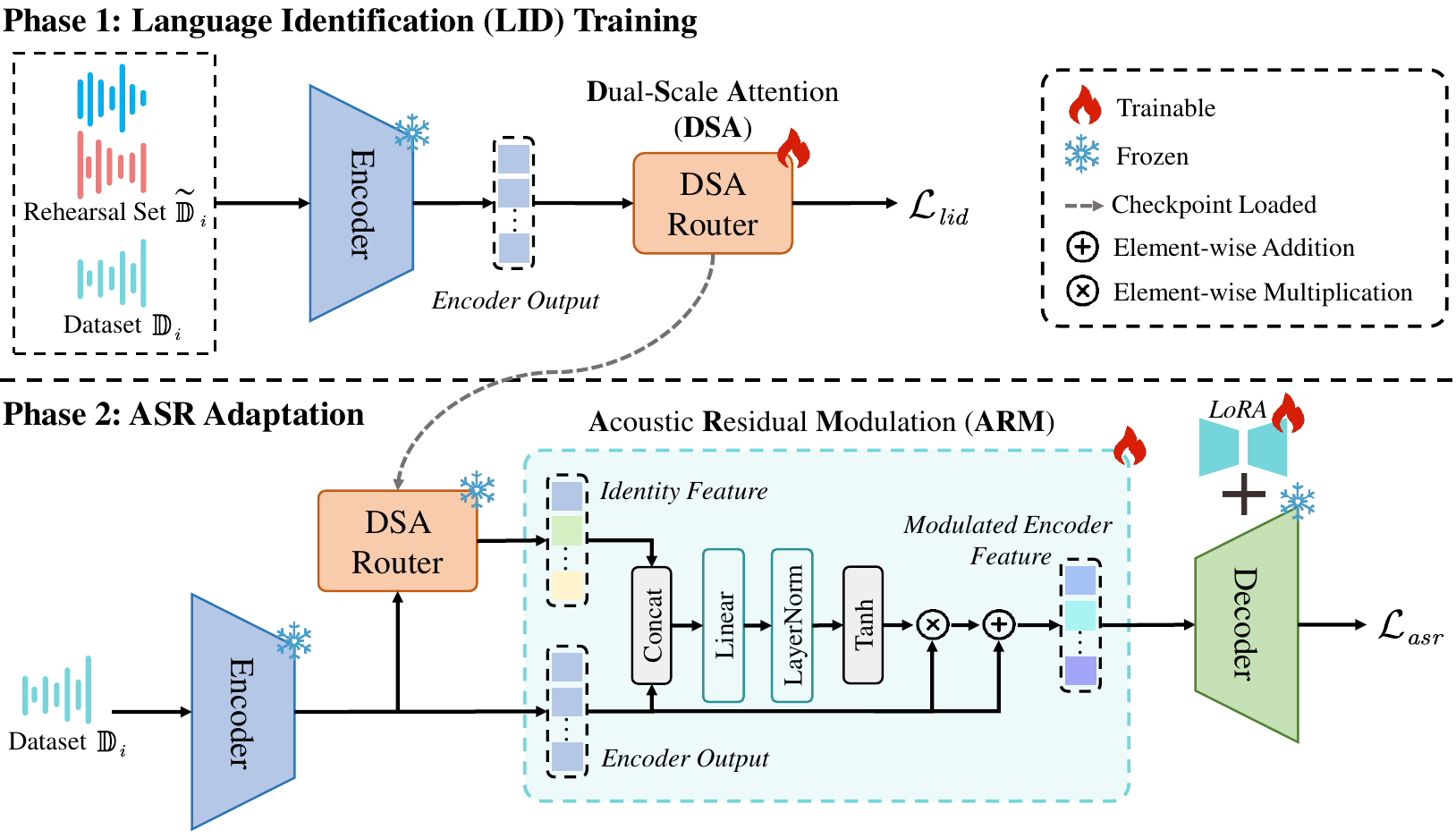}
\caption{Overview of IGA. Phase 1 trains the DSA Router for LID with current-language data and a rehearsal set. Phase 2 trains language-specific ARM, decoder LoRA, and the embeddings of newly added language tokens for ASR adaptation, while the encoder and other decoder parameters remain frozen.}
\label{fig_2}
\end{figure*}

\subsection{Parameter-Efficient Adaptation for ASR}
Parameter-efficient fine-tuning (PEFT) methods, such as adapters \cite{houlsby2019parameter, kannan2019large}, prompt tuning \cite{lester2021power}, and LoRA \cite{song2024lora}, reduce adaptation cost by updating only a small number of parameters. These methods are attractive for MASR because new languages can be added with low storage and training overhead. In continual MASR expansion, PEFT also helps isolate language-specific updates and reduce interference across tasks, making it suitable for ASR adaptation.

Prior work shows that encoder-side LoRA may overfit to limited new-language data \cite{kwok_TwoStage-LoRA-Strategy_2025}, motivating PEFT methods for continual MASR expansion to focus on decoder adaptation. However, acoustic shifts in new languages may induce encoder-decoder mismatch and reduce the effectiveness of decoder-only adaptation. IGA therefore complements decoder LoRA with identity-guided ARM at the encoder-decoder interface.


\section{Methodology}
\label{section3}
\subsection{Problem Definition and Overview}
Let $\mathcal{M}_0=(\mathcal{E},\mathcal{D})$ denote a pretrained multilingual automatic speech recognition (MASR) model, where $\mathcal{E}$ is the speech encoder and $\mathcal{D}$ is the autoregressive decoder. The original model $\mathcal{M}_0$ supports a set of base languages $L_{\text{base}}$, which are treated as task 0. The model then receives $I$ new language tasks sequentially. For $i=1,\dots,I$, task $i$ introduces a new language $L_i$ and is associated with a dataset $\mathbb{D}_i=\{(x_n,y_n)\}_{n=1}^{N_i}$, where $x_n$ is an input speech utterance, $y_n$ is its transcription label, and $N_i$ denotes the number of training samples in task $i$. After learning task $i$, the resulting model $\mathcal{M}_i$ is expected to transcribe speech from all seen languages $L_\text{base}\cup\{L_1,\ldots,L_i\}$ under the language-agnostic inference setting, where the language identity of the input speech is not provided.

IGA follows the frozen-encoder paradigm and keeps $\mathcal{E}$ unchanged throughout continual expansion. Except for LoRA adapters and the embeddings of newly added language tokens, the original decoder parameters are frozen. As shown in Fig. \ref{fig_2}, IGA introduces three components: a globally shared Dual-Scale Attention Router $\mathcal{R}$, a language-specific Acoustic Residual Modulation module $\mathcal{A}_i$, and a language-specific decoder LoRA adapter $\Delta\mathbf{W}_i$. The router predicts the language identity from frozen-encoder outputs, ARM modulates the encoder outputs for the predicted language, and the LoRA adapter provides decoder-side adaptation for transcription.

For each incremental task, IGA is optimized in two phases. In the language identification (LID) phase, $\mathcal{R}$ is trained with the current dataset $\mathbb{D}_i$ and a rehearsal set $\widetilde{\mathbb{D}}_i$ from previously seen languages. SD-DW assigns larger weights to historical samples acoustically similar to the current language, thereby reducing forgetting of confusable languages. In the ASR adaptation phase, $\mathcal{R}$ is frozen, and only the corresponding $\mathcal{A}_i$ and $\Delta\mathbf{W}_i$ are optimized on $\mathbb{D}_i$. During inference, the input speech is first processed by the frozen encoder, and $\mathcal{R}$ predicts its language identity. If the predicted language identity is a base language, the original model $\mathcal{M}_0$ is used directly. If it is an incremental language $L_j, j \leq i$, the corresponding $\mathcal{A}_j$ and $\Delta\mathbf{W}_j$ are activated for transcription.

\begin{figure}[t]
\centering
\includegraphics[width=0.88\columnwidth]{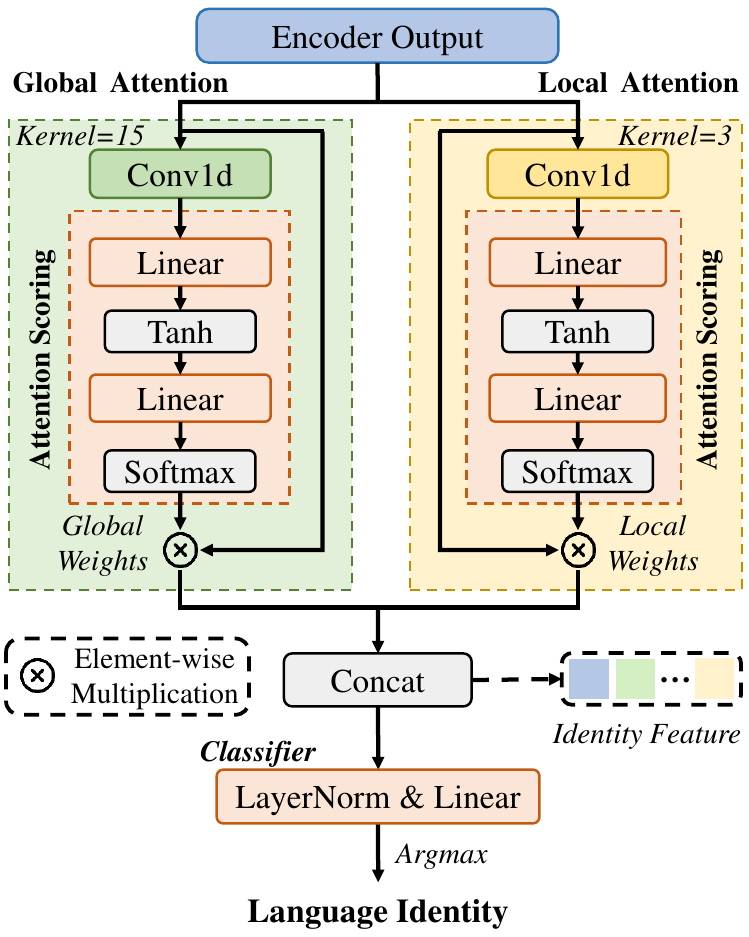}
\caption{Architecture of the DSA Router. The global and local attention branches aggregate frozen-encoder outputs into the router-derived identity feature for LID. For simplicity, the GELU activation in the classifier is omitted.}
\label{fig_3}
\end{figure}

\subsection{Dual-Scale Attention Router}
Whisper-style autoregressive decoding \cite{vaswani2017attention, radford2023robust} conditions content transcription on an initial language token. Under language-agnostic inference, this token must be inferred from the input speech before content decoding. However, decoder-side LID can be biased by the decoder's pretrained language priors, making acoustically similar seen languages more likely to be predicted. An early LID error may then activate an unsuitable transcription path in continual expansion. To avoid this decoder-induced bias, we introduce a decoder-independent Dual-Scale Attention (DSA) Router that predicts language identity directly from frozen-encoder outputs, as shown in Fig. \ref{fig_3}.

Given a batch of input utterances, the frozen encoder $\mathcal{E}$ produces acoustic representations $\mathbf{E} \in \mathbb{R}^{B \times T \times D}$, where $B$, $T$, and $D$ denote the batch size, temporal length, and feature dimension, respectively. DSA first applies two depthwise temporal convolution branches:
\begin{equation}
\mathbf{H}_g=GELU\left( Conv1D_{k=15}\left( \mathbf{E}^{\top} \right) \right) ^{\top},
\end{equation}
\begin{equation}
\mathbf{H}_l=GELU\left( Conv1D_{k=3}\left( \mathbf{E}^{\top} \right) \right) ^{\top}.
\end{equation}
Here, $\mathbf{H}_g,\mathbf{H}_l\in \mathbb{R}^{B\times T\times D}$. The global branch captures longer-range temporal cues, while the local branch preserves shorter-term variations. These two scales provide complementary evidence for language discrimination.

For each branch $s\in\{g, l\}$, DSA computes temporal attention weights:
\begin{equation}
\mathbf{A}_s=\mathrm{Softmax}_{time}\left(\psi_s(\mathbf{H}_s)\right),
\end{equation}
where $\psi_s(\cdot)$ is an attention scoring network and $\mathbf{A}_s\in\mathbb{R}^{B\times T\times 1}$. The softmax is applied along the temporal dimension after masking padded frames, so $\mathbf{A}_{s,t}$ represents the attention weight assigned to the $t$-th frame in branch $s$. The branch-level representation is then obtained by weighted temporal aggregation over the original encoder outputs:
\begin{equation}
\mathbf{F}_s=\sum_{t=1}^{T}\mathbf{A}_{s,t}\cdot \mathbf{E}_{t} \quad s\in \{g,l\},
\end{equation}
where $\textbf{E}_t$ denotes the $t$-th temporal frame of $\textbf{E}$, with the batch dimension omitted for clarity. Finally, the global and local representations are concatenated as the router-derived identity feature $\mathbf{F}_{\text{id}}=[\mathbf{F}_g;\mathbf{F}_l]\in\mathbb{R}^{B\times 2D}$, which is fed into the classifier for LID. By combining dual-scale temporal evidence, the DSA Router provides a more discriminative identity representation for language routing, particularly when newly added languages are acoustically close to previously seen ones.

\begin{algorithm}[t]
\caption{Similarity-Defense Dynamic Weighting}
\label{alg}
\renewcommand{\algorithmicrequire}{\textbf{Input:}}
\renewcommand{\algorithmicensure}{\textbf{Output:}}
\begin{algorithmic}[1]
\REQUIRE Current task index $i$, mixed dataset $\mathbb{D} = \mathbb{D}_i \cup \widetilde{\mathbb{D}}_i$, historical prototypes $\{\mathbf{p}_l\}_{l \in {{L}_{\text{base}}} \cup \{L_1,\dots,L_{i-1}\}}$, frozen encoder $\mathcal{E}$, hyperparameter $\gamma$
\ENSURE Sample weights $\{w_n\}_{n=1}^{|\mathbb{D}|}$
\STATE $\mathbf{p}_i \leftarrow \text{L2Norm}(\text{MeanPool}(\mathcal{E}(\mathbb{D}_i)))$
\STATE $\mathbf{p}_{\text{base}} \leftarrow \frac{1}{|{L}_{\text{base}}|} \sum_{l \in {L}_{\text{base}}} \mathbf{p}_l$
\STATE $\hat{\mathbf{p}}_i \leftarrow \text{L2Norm}(\mathbf{p}_i - \mathbf{p}_{\text{base}})$
\FOR{$l \in {L}_{\text{base}} \cup \{L_1,\dots,L_{i-1}\}$}
    \STATE $\hat{\mathbf{p}}_l \leftarrow \text{L2Norm}(\mathbf{p}_l - \mathbf{p}_{\text{base}})$
    \STATE $sim_l \leftarrow \hat{\mathbf{p}}_i^\top \hat{\mathbf{p}}_l$
\ENDFOR
\FOR{each sample $(x_n,\ell_n)$ in $\mathbb{D}$}
    \IF{$\ell_n = L_i$}
        \STATE $w_n \leftarrow 1$
    \ELSE
        \STATE $w_n \leftarrow 1 + \gamma \cdot \max(0, sim_{\ell_n})^2$
    \ENDIF
\ENDFOR
\RETURN $\{w_n\}_{n=1}^{|\mathbb{D}|}$
\end{algorithmic}
\end{algorithm}

\subsection{Similarity-Defense Dynamic Weighting}
During the LID phase, the router is optimized on a mixed set $\mathbb{D} = \mathbb{D}_i \cup \tilde{\mathbb{D}}_i$. A standard LID loss treats all rehearsal samples equally. However, when a historical language is acoustically close to the current language, its decision region is more likely to be overwritten by current-language updates, especially with limited rehearsal data. To mitigate such LID forgetting, Similarity-Defense Dynamic Weighting (SD-DW) assigns larger weights to rehearsal samples from historical languages that are more similar to the current language.

SD-DW estimates language similarity using prototypes derived from the frozen encoder. Direct cosine similarity between raw language prototypes provides limited contrast, because the shared pretrained acoustic space produces nearly saturated similarities. SD-DW therefore uses the centroid of base-language prototypes as a global reference. It subtracts this centroid from current and historical prototypes, normalizes the centered prototypes, and computes their cosine similarity to measure relative acoustic proximity.

Based on the centered similarities, current-language samples keep the default weight, while rehearsal samples from more similar historical languages are up-weighted and those from dissimilar languages are not emphasized. This strategy helps preserve historical LID decision regions and strengthen boundaries between the current language and confusable historical languages with limited rehearsal data. The detailed weighting procedure is summarized in Algorithm \ref{alg}.

\subsection{Acoustic Residual Modulation}
After language identification, IGA activates the language-specific Acoustic Residual Modulation (ARM) module corresponding to the predicted language at the encoder-decoder interface. Although freezing the encoder preserves pretrained acoustic knowledge, acoustic shifts in a new language can make its encoder representations less compatible with the pretrained decoder. To bridge this mismatch, ARM applies identity-conditioned residual corrections to reshape the frozen-encoder outputs into representations better suited to the decoder.

Each new language $L_i$ is assigned an independent ARM module $\mathcal{A}_i$, enabling separate recalibration patterns for different languages. ARM is conditioned on the router-derived identity feature $\mathbf{F}_{\text{id}}$, so the modulation can exploit input-dependent identity information captured by the router.

Specifically, given the encoder output $\mathbf{E}\in\mathbb{R}^{B \times T \times D}$ and the identity feature $\mathbf{F}_{\text{id}}\in\mathbb{R}^{B\times 2D}$, ARM first projects them into a shared feature space:
\begin{equation}
\mathbf{E}_p=\mathbf{W}_e\mathbf{E},
\end{equation}
\begin{equation}
\mathbf{F}_p=\mathbf{W}_f\mathbf{F}_{id},
\end{equation}
where $\mathbf{W}_e$ and $\mathbf{W}_f$ are learnable linear projections. The projected identity feature $\mathbf{F}_p$ is expanded along the temporal dimension and concatenated with $\mathbf{E}_p$. A gated modulation network then generates feature-wise modulation weights:
\begin{equation}
\mathbf{G}=\text{Tanh}\left( \mathrm{LayerNorm}\left( \mathbf{W}_m\left[ \mathbf{E}_p;\mathbf{F}_{p}^\text{expand} \right] \right) \right).
\end{equation}
Here, $\mathbf{G}$, $\mathbf{E}_p$, and the expanded $\mathbf{F}_{p}^\text{expand}$ are aligned over the $B \times T$ dimensions. We initialize $\mathbf{W}_m$ to zero so that ARM starts from an identity mapping, which helps preserve the pretrained encoder-decoder alignment at the beginning of training. The final encoder representation is obtained through residual modulation \cite{he_Deep-Residual-Learning_2016}:
\begin{equation}
\mathbf{E}' = \mathbf{E} \odot \mathbf{G} + \mathbf{E},
\end{equation}
where $\odot$  denotes element-wise multiplication. The modulated representation $\mathbf{E}'$ is then fed into the decoder equipped with the corresponding LoRA adapter. In this way, ARM uses the identity feature to recalibrate encoder outputs while keeping the encoder frozen.

\subsection{Loss Function}
For the LID phase, we use a weighted cross-entropy loss over the mixed set $\mathbb{D} = \mathbb{D}_i \cup \tilde{\mathbb{D}}_i$:
\begin{equation}
\mathcal{L}_{\text{lid}} = \frac{\sum_{n=1}^{|\mathbb{D}|} w_n \cdot \text{CE}(\textbf{z}_n, \ell_n)}{\sum_{n=1}^{|\mathbb{D}|} w_n},
\end{equation}
where $\textbf{z}_n$ denotes the language logits produced by the DSA Router, $\ell_n$ is the corresponding language identity label, and $w_n$ is the sample weight computed by SD-DW.

The ASR phase uses the standard sequence-to-sequence cross-entropy loss on the current dataset $\mathbb{D}_i$:
\begin{equation}
\mathcal{L}_{\text{asr}} = \frac{1}{|\mathbb{D}_i|} \sum_{n=1}^{|\mathbb{D}_i|} \text{CE}(\textbf{p}_n, y_n),
\end{equation}
where $\textbf{p}_n$ is the transcription distribution produced by the LoRA-adapted decoder from the modulated encoder output, and $y_n$ is the transcription label.

\section{Experiments}
\label{section4}
\subsection{Dataset}
We conduct experiments on Common Voice 13 following the CL-MASR benchmark \cite{dellalibera_CLMASR-Continual-Learning_2024}. The setting contains 10 base languages and 10 sequentially introduced new languages. The base languages are English (en), Chinese (zh-CN), German (de), Spanish (es), Russian (ru), French (fr), Portuguese (pt), Japanese (ja), Turkish (tr), and Polish (pl). The new languages, in learning order, are Kinyarwanda (rw), Esperanto (eo), Kabyle (kab), Luganda (lg), Meadow Mari (mhr), Central Kurdish (ckb), Abkhaz (ab), Kurmanji Kurdish (kmr), Frisian (fy-NL), and Interlingua (ia), all of which are unsupported by Whisper \cite{radford2023robust}. The base languages are treated as task 0, and the new languages are learned sequentially from task 1 to task 10. Following CL-MASR, we use up to 10 hours of training data, 1 hour of validation data, and 1 hour of test data for each language. 

\begin{table*}[t]
    \renewcommand{\arraystretch}{1.1} 
    \setlength{\tabcolsep}{0.97mm} 
    \centering
    \small
        \begin{tabular}{c l c c c c c c c c c c c}
            \hline
            \multicolumn{1}{c}{}&\multirow{2}{*}{\textbf{Method}} &\textbf{Task1} &\textbf{Task2} &\textbf{Task3} &\textbf{Task4} &\textbf{Task5} &\textbf{Task6} &\textbf{Task7} &\textbf{Task8} &\textbf{Task9} &\textbf{Task10} & \multirow{2}{*}{\textbf{AVG$\downarrow$}}\\
            \multicolumn{2}{c}{} & rw & eo & kab & lg & mhr & ckb & ab & kmr & fy-NL & ia & \\
            \hline
            \multirow{7}{*}{\rotatebox{90}{Whisper-small}}&FT \cite{dellalibera_CLMASR-Continual-Learning_2024} & 111.82 & 84.74 & 139.92 & 103.58 & 100.10 & 102.86 & 101.92 & 115.60 & 115.27 & 114.01 & 100.90 \\
            \cdashline{2-13}
            \multicolumn{1}{c}{} &MAS \cite{aljundi2018memory} & 62.25 & 66.92 & 87.92 & 88.78 & 87.48 & 96.47 & 102.47 & 141.00 & 133.89 & 121.45 & 91.70 \\ 
            \multicolumn{1}{c}{} &ER \cite{rolnick2019experience} & 65.72 & 58.17 & 64.38 & 68.69 & 66.12 & 67.47 & 72.21 & 74.98 & 71.62 & 67.24 & 63.34 \\
            \cdashline{2-13}
            \multicolumn{1}{c}{} &A-GEM-M \cite{kwok_Continual-Learning-Optimizations_2024}  & 47.42 & 47.38 & 53.58 & 57.24 & 58.56 & 58.79 & 60.33 & 62.21 & 61.48 & 58.21 & 53.21 \\
            \multicolumn{1}{c}{} &ER-E-B \cite{kwok_Continual-Learning-Embedding_2024} & 47.92 & 45.71 & 52.83 & 56.84 & 58.39 & 58.36 & 60.08 & 61.99 & 61.08 & 57.94 & 52.84 \\
            \multicolumn{1}{c}{} &Two-Stage LoRA \cite{kwok_TwoStage-LoRA-Strategy_2025} & 49.72 & 42.20 & 51.46 & 56.05 & 53.53 & 58.50 & 57.88 & 59.66 & 57.05 & 59.01 & 51.38 \\
            \cdashline{2-13}
            \multicolumn{1}{c}{} &IGA (Ours) & \textbf{47.20} & \textbf{38.94} & \textbf{47.65} & \textbf{52.31} & \textbf{49.20} & \textbf{50.45} & \textbf{52.89} & \textbf{54.76} & \textbf{52.52} & \textbf{50.15} & \textbf{46.92} \\
            \hline
            
            \multirow{7}{*}{\rotatebox{90}{Whisper-large-v2}} &FT \cite{dellalibera_CLMASR-Continual-Learning_2024} & 117.42 & 81.65 & 131.98 & 105.04 & 99.57 & 103.32 & 102.24 & 118.97 & 117.39 & 106.14 & 99.69 \\
            \cdashline{2-13}
            \multicolumn{1}{c}{} &MAS \cite{aljundi2018memory} & 57.40 & 55.08 & 74.57 & 80.01 & 91.30 & 96.00 & 100.36 & 93.56 & 93.21 & 90.05 & 76.76 \\ 
            \multicolumn{1}{c}{} &ER \cite{rolnick2019experience} & 55.79 & 46.86 & 53.22 & 60.01 & 57.18 & 58.43 & 63.06 & 63.44 & 61.81 & 56.68 & 53.58 \\
            \cdashline{2-13}
            \multicolumn{1}{c}{} &A-GEM-M \cite{kwok_Continual-Learning-Optimizations_2024} & 40.93 & 34.16 & 44.60 & 47.98 & 48.68 & 49.27 & 51.63 & 53.52 & 51.81 & 48.99 & 44.04 \\
            \multicolumn{1}{c}{} &ER-E-B \cite{kwok_Continual-Learning-Embedding_2024} & 42.43 & 35.83 & 46.35 & 49.38 & 50.52 & 51.27 & 53.50 & 54.52 & 52.52 & 50.08 & 45.39 \\
            \multicolumn{1}{c}{} &Two-Stage LoRA \cite{kwok_TwoStage-LoRA-Strategy_2025} & 39.38 & 30.90 & 39.60 & 43.42 & 41.19 & 44.02 & 45.40 & 51.48 & 44.35 & 45.11 & 39.79 \\
            \cdashline{2-13}
            \multicolumn{1}{c}{} &IGA (Ours) & \textbf{38.11} & \textbf{29.89} & \textbf{38.07} & \textbf{41.02} & \textbf{38.92} & \textbf{41.02} & \textbf{42.72} & \textbf{44.16} & \textbf{41.02} & \textbf{41.15} & \textbf{37.22} \\
            \hline
        \end{tabular}
        \caption{AWER (\%) on the CL-MASR benchmark across 10 incremental tasks. AVG denotes the average AWER from Task 0 to Task 10. Task 0 is omitted from the table due to space constraints. Lower is better. \label{table1}}
\end{table*}

\begin{figure*}[t]
\centering
\includegraphics[width=6.92 in]{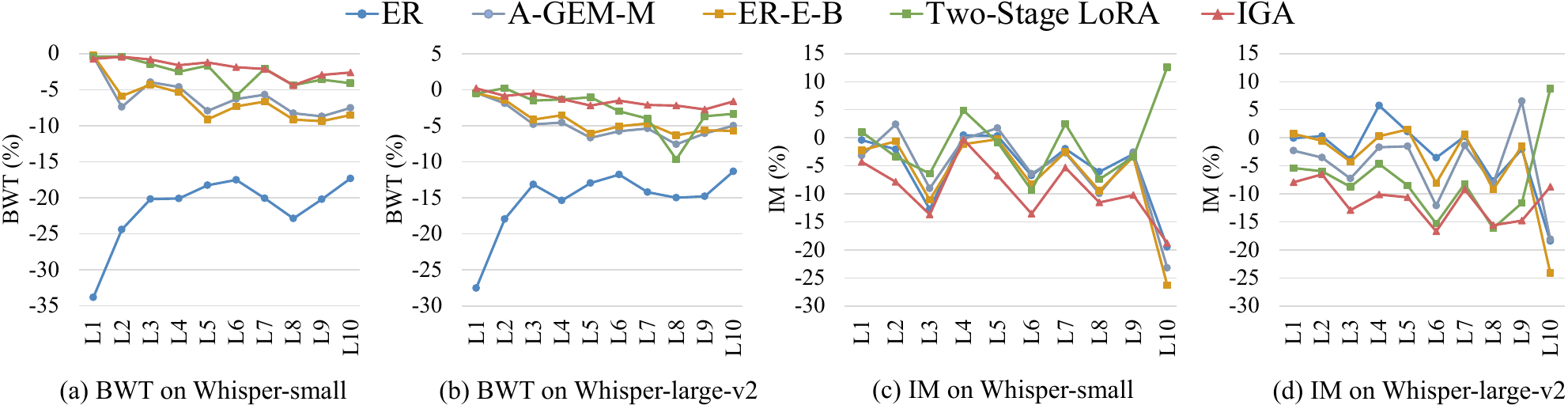}
\caption{BWT (\%) and IM (\%) across 10 incremental tasks on Whisper-small and Whisper-large-v2, where L1–L10 follow the learning order in the Dataset section. Larger BWT and lower IM values are better. FT and MAS are omitted for visual clarity.}
\label{fig_4}
\end{figure*}

\subsection{Evaluation Metrics}
Following CL-MASR \cite{dellalibera_CLMASR-Continual-Learning_2024, ravanelli2021speechbrain}, we adopt average word error rate (AWER), backward transfer (BWT), and intransigence measure (IM) to evaluate ASR performance. Since IGA explicitly introduces a language identification router, we additionally report average accuracy (AACC) as a LID metric. Let $T$ denote the total number of tasks, where task 0 contains all base languages and tasks $1,\dots,T − 1$ correspond to newly introduced languages. Hence, $T = 11$ in our setting. Let $\text{WER}_{t,i}$ denote the word error rate on task $i$ after training task $t$, and $\text{ACC}_{t,i}$ denote the corresponding language identification accuracy.

\subsubsection{AWER} measures average recognition performance over all seen tasks:
\begin{equation}
\text{AWER}_t = \frac{1}{t+1}\sum_{i=0}^{t}\text{WER}_{t,i} \quad t=0,\ldots,{T-1}.
\end{equation}

\subsubsection{BWT} measures the effect of learning new tasks on previously learned tasks:
\begin{equation}
\text{BWT}_t = \frac{1}{t}\sum_{i=0}^{t-1}(\text{WER}_{i,i}-\text{WER}_{t,i}) \quad t=1,\ldots,T-1.
\end{equation}
Since lower WER is better, a negative BWT indicates forgetting, while a larger BWT indicates better retention or positive transfer.

\subsubsection{IM} evaluates the gap between continual learning and a joint training reference $\text{WER}_t^{\text{joint}}$ on the current task:
\begin{equation}
\text{IM}_t = \text{WER}_{t,t}-\text{WER}_t^{\text{joint}} \quad t=1,\ldots,T-1.
\end{equation}
Lower IM indicates a smaller gap relative to joint training and better plasticity for the newly introduced language.

\subsubsection{AACC} measures the average LID accuracy over all seen tasks:
\begin{equation}
\text{AACC}_t = \frac{1}{t+1}\sum_{i=0}^{t}\text{ACC}_{t,i} \quad t=0,\ldots,T-1.
\end{equation}

\subsection{Experimental Setup}
We use Whisper-small and Whisper-large-v2 as backbones with frozen encoders throughout continual learning. For IGA, the global and local convolution kernel sizes are set to 15 and 3, respectively, and the hidden dimension of the DSA classifier is 256. LoRA is applied to the decoder attention and linear layers with rank 16 and a scaling coefficient of 64. 

Both the LID-training and ASR-adaptation phases are run for 2 epochs using the AdamW optimizer with a learning rate of $10^{-4}$ and gradient clipping at 5. Before each LID phase, the current task data are mixed with randomly sampled rehearsal data from previously seen languages at a replay ratio of 10\%, and the SD-DW coefficient $\gamma$ is set to 4.

\section{Results and Discussion}
\label{section5}
\subsection{Main Results}
We compare IGA with naive fine-tuning (FT), the two best-performing general continual learning baselines from CL-MASR, ER and MAS, and state-of-the-art MASR-specific methods, including A-GEM-M, ER-E-B, and Two-Stage LoRA. All baselines use the trainable components and optimization settings reported in their original papers. Based on the results in Table \ref{table1} and Fig. \ref{fig_4}, we have the following observations:
\begin{itemize}
    \item Our model achieves the lowest AWER after each incremental task on Whisper-small and Whisper-large-v2. Compared with the strongest baseline, Two-Stage LoRA, it reduces the average AWER by 4.46 and 2.57 percentage points, respectively, demonstrating its effectiveness under language-agnostic inference. 
    
    \item IGA also obtains favorable BWT and IM across incremental tasks, indicating a competitive stability-plasticity trade-off. The main exception is the IM for ia at Task 10, where replay-based baselines such as A-GEM-M and ER-E-B may benefit from using historical samples during ASR training, while IGA adapts ASR modules only with current-language data. Nevertheless, IGA achieves the best overall AWER while maintaining competitive BWT and IM values.
    
    \item The consistent improvements on both Whisper backbones show that IGA remains effective across different model scales.
\end{itemize}

\begin{table}[t]
    \renewcommand{\arraystretch}{1.1} 
    \centering
        \begin{tabular}{l c c c c}
            \hline
            \multirow{2}{*}{\textbf{Model}} &\multicolumn{2}{c}{\textbf{Whisper-small}} &\multicolumn{2}{c}{\textbf{Whisper-large}} \\
            \cmidrule(lr){2-3} \cmidrule(lr){4-5}
            \multicolumn{1}{c}{} &\textbf{Task10} &\textbf{AVG$\uparrow$} &\textbf{Task10} &\textbf{AVG$\uparrow$} \\
            \hline
            \multicolumn{1}{l}{MLP-3} &75.28 &85.14 &79.59 &85.09 \\
            \multicolumn{1}{l}{MLP-6} &78.06 &85.71 &73.13 &84.88 \\
            \multicolumn{1}{l}{LID LoRA}  &85.42 &90.16 &83.82 &92.22 \\
            \hdashline
            \multicolumn{1}{l}{DSA (Ours)} &\textbf{90.56} &\textbf{93.76} &\textbf{87.88} &\textbf{94.35} \\
            \hline
        \end{tabular}
        \caption{Comparison of LID routers in AACC (\%). MLP-3 and MLP-6 denote three- and six-layer MLP routers. Due to space constraints, we report only Task 10 and AVG, which denote final and task-average performance, respectively. For compactness, Whisper-large denotes Whisper-large-v2 in Tables 2–4. Higher is better.\label{table2}}
        
\end{table}

\begin{table}[t]
    \renewcommand{\arraystretch}{1.1} 
    \setlength{\tabcolsep}{1mm} 
    \centering
        \begin{tabular}{c c c c c c c}
            \hline
            \multirow{2}{*}{\textbf{Global}}&\multirow{2}{*}{\textbf{Local}}&\multirow{2}{*}{\textbf{SD-DW}} &\multicolumn{2}{c}{\textbf{Whisper-small}} &\multicolumn{2}{c}{\textbf{Whisper-large}} \\
            \cmidrule(lr){4-5} \cmidrule(lr){6-7}
            \multicolumn{3}{c}{} &\textbf{Task10} &\textbf{AVG$\uparrow$} &\textbf{Task10} &\textbf{AVG$\uparrow$} \\
            \hline
            \ding{51} &\ding{55} &\ding{51} &89.26 &93.14 &87.87 &93.81 \\
            \ding{55} &\ding{51} &\ding{51} &88.56 &93.00 &\textbf{88.68} &93.40 \\
            \ding{55} &\ding{55} &\ding{51} &75.07 &84.80 &77.56 &83.02 \\
            \ding{51} &\ding{51} &\ding{55} &88.85 &93.20 &86.60 &94.17 \\
            \hdashline
            \ding{51} &\ding{51} &\ding{51} &\textbf{90.56} &\textbf{93.76} &87.88 &\textbf{94.35} \\
            \hline
        \end{tabular}
        \caption{Ablation results on DSA components in AACC (\%). When both attention branches are disabled, mean pooling over frozen-encoder outputs is used for LID. Higher is better.\label{table3}}
\end{table}

\subsection{Ablation Studies}

\subsubsection{Dual-Scale Attention Router Ablation} To validate the effectiveness of the router architecture, we compare DSA with decoder-independent MLP routers \cite{liu2024parameter} and decoder-side LID LoRA \cite{kwok_TwoStage-LoRA-Strategy_2025}. As shown in Table \ref{table2}, DSA consistently outperforms both MLP routers and LID LoRA on both backbones, showing that dual-scale temporal attention better captures acoustic cues from frozen-encoder outputs for distinguishing languages.

To further analyze the internal design of DSA, we ablate the global branch, local branch, and SD-DW. As shown in Table \ref{table3}, replacing both attention branches with mean pooling causes a substantial AACC drop, while either single branch remains inferior to the full router, indicating that global and local temporal cues are complementary. Disabling SD-DW also reduces AACC, supporting the usefulness of similarity-aware weighting for preserving decision boundaries of confusable historical languages.

\subsubsection{Acoustic Residual Modulation Module Ablation} As shown in Table \ref{table4}, we remove or replace key components of ARM. Without ARM, AWER increases on both backbones, showing the benefit of modulating encoder outputs while keeping the encoder frozen. Replacing the router-derived identity feature with an encoder-derived embedding also degrades performance, confirming the benefit of conditioning ARM on the router identity feature. Shared ARM performs worse than language-specific ARM, further supporting separate modulation parameters for each new language.

\begin{table}[t]
    \renewcommand{\arraystretch}{1.1} 
    \centering
        \begin{tabular}{l c c c c}
            \hline
            \multirow{2}{*}{\textbf{Model}} &\multicolumn{2}{c}{\textbf{Whisper-small}} &\multicolumn{2}{c}{\textbf{Whisper-large}} \\
            \cmidrule(lr){2-3} \cmidrule(lr){4-5}
            \multicolumn{1}{c}{} &\textbf{Task10} &\textbf{AVG$\downarrow$} &\textbf{Task10} &\textbf{AVG$\downarrow$} \\
            \hline
            \multicolumn{1}{l}{w/o ARM} &54.86 &50.85 &44.16 &39.69 \\
            \multicolumn{1}{l}{w/o Identity} &52.80 &48.71 &43.84 &39.50 \\
            \multicolumn{1}{l}{Shared ARM} &51.66 &48.17 &41.98 &37.53 \\
            \hdashline
            \multicolumn{1}{l}{ARM (Ours)} &\textbf{50.15} &\textbf{46.92} &\textbf{41.15} &\textbf{37.22} \\
            \hline
        \end{tabular}
        \caption{Ablation results on ARM in AWER (\%). "w/o Identity" uses an encoder-derived embedding, and "Shared ARM" uses one ARM for all new languages. Lower is better.\label{table4}}
\end{table}

\begin{figure}[t]
\centering
\includegraphics[width=0.9\columnwidth]{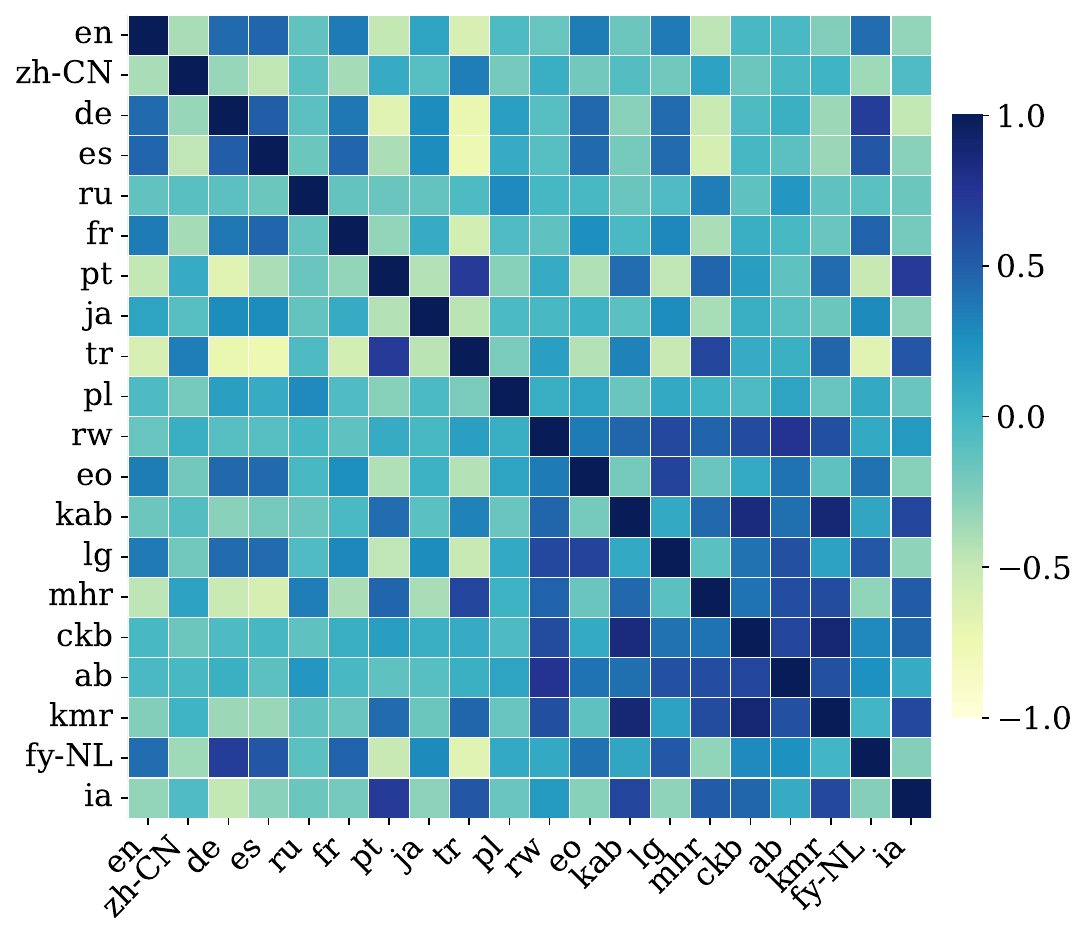}
\caption{Centered prototype cosine similarity matrix used by SD-DW after subtracting the base-language centroid.}
\label{fig_5}
\end{figure}

\subsection{Visualization}
To analyze the similarity estimation used in SD-DW, we visualize the centered prototype similarity matrix in Fig. \ref{fig_5}. Raw frozen-encoder prototype similarities are nearly saturated, with most values above 0.95, providing limited contrast between languages. After base-centroid subtraction, the centered matrix more clearly separates acoustically close and distant language pairs, enabling SD-DW to selectively up-weight historical samples from languages acoustically similar to the current language.

\section{Conclusion}
\label{section6}
In this paper, we propose IGA to address the challenges of continual MASR expansion under language-agnostic inference. IGA consists of the DSA Router, SD-DW, and ARM. The DSA Router decouples LID from autoregressive decoding by extracting complementary dual-scale temporal cues from frozen-encoder outputs. SD-DW mitigates LID forgetting by selectively up-weighting historical samples from languages acoustically similar to the current language. ARM recalibrates frozen-encoder outputs before LoRA-based decoding to reduce encoder-decoder mismatch. Experimental results show that IGA consistently outperforms the compared continual MASR methods while improving LID reliability and effectively balancing stability and plasticity.

\appendix
\bigskip

\bibliography{ref}

\end{document}